\pdfoutput=1
\def\named{1}
\documentclass[12pt]{article}
\usepackage[T1]{fontenc}
\usepackage[utf8]{inputenc}
\usepackage{lmodern,microtype,amsmath,amssymb,graphicx,booktabs}
\usepackage[authoryear,round]{natbib}
\usepackage[hidelinks]{hyperref}
\def\spacingset#1{\renewcommand{\baselinestretch}{#1}\small\normalsize}

\newcommand{\papertitle}{TERRAIN: separating the cellular response from the tumor gradient in multiplexed tissue images}
\begin{document}
\spacingset{1}
\ifdefined\named
  \title{\bf \papertitle}
  \author{Sagnik Bhadury\thanks{This work was supported by the National Cancer Institute under Grant R37CA214955.
    Corresponding author: Sagnik Bhadury, bhadury@upenn.edu.}\hspace{.2cm}\\
    Department of Biostatistics, Epidemiology and Informatics,\\
    University of Pennsylvania\\
    Timothy L. Frankel\\
    Department of Surgery, University of Michigan\\
    and \\
    Arvind Rao\\
    Departments of Computational Medicine and Bioinformatics,\\
    Biostatistics, and Biomedical Engineering,\\
    University of Michigan}
  \date{}
  \maketitle
\else
  \bigskip\bigskip\bigskip
  \begin{center}{\LARGE\bf \papertitle}\end{center}
  \medskip
\fi
\bigskip
\begin{abstract}
Multiplexed tissue imaging locates every cell in a tumor section, and cohorts of such images are used to ask whether a
cell population is arranged around the tumor differently between groups of patients. The usual summary,
a correlation between the local densities of two cell types, mixes two features of the tissue: how the second cell type
responds to tumor density, and how steeply the tumor density itself varies. We propose TERRAIN, a two-stage Bayesian
model that separates the two. Its first stage, a Poisson log-normal model for the binned cell counts of each tissue
core, regresses the latent density of a responder cell type on that of the tumor cells. Its second stage compares the core-level responses between groups of patients and weights each core by the information it
holds. In simulations in which only the tumor gradient differed, TERRAIN reported a difference at close to the nominal
rate, whereas a correlation analysis and three published spatial methods reported differences far more often; when the
responses differed, TERRAIN detected every difference. Applied to every annotated cell type in colorectal and liver
cancer cohorts, TERRAIN found that B cells and biliary cells follow tumor density differently between prognostic groups.
\end{abstract}

\vfill
\newpage
\spacingset{1.8} %
\section{Introduction}
\label{sec:intro}

\paragraph{Disease and its burden.} Colorectal and liver cancers are the second and third leading causes of cancer death
worldwide, and accounted for 9.4\% and 8.3\% of the almost 10 million cancer deaths estimated for 2020
\citep{Sung2021}. In both diseases, the tissue around the tumor carries prognostic information beyond the tumor
itself. Colorectal cancers with a Crohn's-like lymphoid reaction at the invasive margin have a better outcome than those
with diffuse inflammatory infiltration \citep{Graham1990,Schurch2020}, and in hepatocellular carcinoma, microvascular
invasion predicts poor survival after resection \citep{Qin2022}.

\paragraph{Biological mechanism.} Tumor cells are not spread evenly over a section of tissue. They grow in nests and
sheets separated by stroma, so that their density rises and falls across the section, and other cells take their
positions relative to this pattern. Lymphoid aggregates of B and T cells form at the invasive margin of colorectal
cancers with a Crohn's-like reaction \citep{Graham1990,Gulubova2024}, and in the liver, a reaction of biliary-type
ductules surrounds non-invasive nodules but is absent at the invasive front of hepatocellular carcinoma \citep{Park2007}.
How closely a cell population follows the density of tumor cells is therefore a readout of how the tissue is organized
around the tumor.

\paragraph{Technology and motivating datasets.} Co-detection by indexing (CODEX) images dozens of protein markers on a
single tissue section, and segmentation of the images gives the location and the type of every cell
\citep{Goltsev2018,Black2021}. We analyze two CODEX cohorts of tissue microarray cores: 140 colorectal
cancer cores from 35 patients \citep{Schurch2020} and one core from each of 287 patients with hepatocellular carcinoma
\citep{Qiu2024}.

\paragraph{Scientific question.} For every annotated cell type we ask whether it follows the density of tumor cells
differently between groups of patients: tumors with diffuse inflammatory infiltration against tumors with a
Crohn's-like reaction, and tumors with vascular tumor emboli against tumors without.

\paragraph{Statistical challenges.} Answering this question poses four challenges. (1) The usual summary, a correlation
between the local densities of two cell types, mixes two features of the tissue: how the density of the second cell
type changes with tumor density, which we call the \emph{response}, and how much the tumor density varies across the
section, which we call the \emph{tumor gradient}. Two groups of patients can therefore differ in correlation only because
their tumors grow differently. (2) Both densities are latent. The observed counts scatter around them, so that a
regression on the observed counts of tumor cells is attenuated, and more so when the gradient is shallow. (3) Cores
differ widely in how much they reveal: a core with ten B cells says little about the response of B cells, and many cores
hold no cells of a rare type at all. (4) Cores are nested in patients, and the patient is the unit of replication.

\paragraph{Existing methods.} Methods that compare the arrangement of two cell types between groups of patients fall
into three classes. The first summarizes each image by a spatial statistic and compares the summaries between groups:
spicyR compares L-functions with a weighted mixed model \citep{Canete2022}, and SpaceANOVA compares pair correlation
functions by a functional analysis of variance \citep{Seal2024}. However, these statistics measure co-occurrence against
a reference of complete spatial randomness, so they change when the tumor cells cluster more tightly even if the second
cell type responds to them in the same way. The second class models an image as a multivariate spatial point process and
estimates the dependence between cell types with its uncertainty, pooling information across images and patients
\citep{Eliason2025,Lee2025,Eliason2026}; a related Bayesian approach estimates networks of conditional dependence from
smoothed densities within regions of the tissue defined by tumor intensity \citep{Bhadury2026}. However, their targets,
a cross-type correlation, a conditional dependence or a measure of co-localization, depend on the tumor gradient as well
as on the response, by challenge (1). The third class regresses the counts of the second cell type in each bin on the
observed counts of tumor cells with a Poisson mixed model \citep{Bates2015}. However, the observed counts measure the
latent density with error, and the slope is attenuated by an amount that depends on the gradient, which is challenge
(2). None of these classes separates the response from the gradient while weighting each core by its information. To
address these challenges, we propose TERRAIN (Tumor gradiEnt, Response and aRrAngement from Image couNts).

\begin{figure}[t]
\centering
\includegraphics[width=\textwidth]{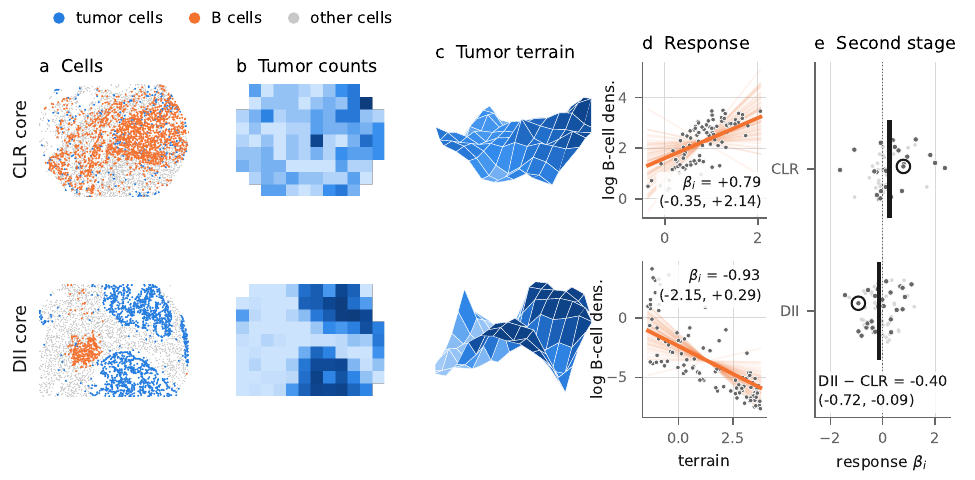}
\caption{TERRAIN on two colorectal cores, one per group, with B cells as the responder. (a) Cells. (b) Tumor cells per
bin inside the tissue. (c) Posterior mean of the tumor terrain, the latent log tumor density (Section~\ref{sec:terrain}).
(d) Latent log B-cell density, adjusted for the other cells and the curvature term, against the terrain; orange lines
are posterior draws of the response $\beta_i$. (e) Second stage: responses of all cores by group (grey, fewer than 20 B
cells), posterior group means (bars), the cores of panels a--d (rings) and the contrast with its 95\% credible interval.}
\label{fig:pipeline}
\end{figure}

\paragraph{Novel contributions.} TERRAIN makes three main contributions. (a) It separates the response from the gradient
(challenges 1 and 2): the latent log density of the responder is regressed on the latent log density of the tumor cells
within a Poisson log-normal model for binned counts \citep{AitchisonHo1989,Moller1998}, so that each has its own
parameter and the correlation becomes a derived quantity (Section~\ref{sec:response}). (b) It weighs each core by what
the core has revealed (challenges 3 and 4): the core-level responses enter a hierarchical second stage with their own
uncertainty, as studies do in a random-effects meta-analysis \citep{Smith1995}, with the first-stage prior divided out
and no threshold on the number of cells (Section~\ref{sec:patients}). (c) It is evaluated against a rule fixed before the simulation results were seen, and against one method from each class above (Section~\ref{sec:simulation}). Applied to every
annotated cell type, TERRAIN found responses of B cells in colorectal and of biliary cells in liver cancer that differ
between groups (Section~\ref{sec:data}). Figure~\ref{fig:pipeline} follows two colorectal cores through the method.

\paragraph{Roadmap.} Section~\ref{sec:model} states the model, Section~\ref{sec:simulation} the simulation study,
Section~\ref{sec:data} the analysis of the two cohorts, and Section~\ref{sec:discussion} limitations and extensions.
TERRAIN is implemented in the Python package \texttt{terrain}, with both stages written in Stan.

\section{The TERRAIN model}
\label{sec:model}

The name of TERRAIN reflects how we view a tissue core: the density of tumor cells forms a surface over the core, with
peaks in the tumor nests and valleys in the stroma. TERRAIN estimates how steep this surface is, and separately how the
density of another cell population, the \emph{responder}, changes along it; the responder can be any annotated cell
type. The first stage describes the counts within each core through latent density surfaces, and the second compares
the core-level parameters between groups of patients, weighting each core by what it has revealed.

\subsection{Observed data and notation}
\label{sec:notation}
Suppose the total number of patients is $N$ and patient $p$ contributes $n_p$ tissue cores. For core $i$ of patient
$p$, our observed datum consists of (i) the two-dimensional location of every segmented cell, (ii) the type of each
cell, and (iii) a patient-level label $G_p$, such as the pattern of immune infiltration at the tumor margin. We divide
the bounding rectangle of each core into a $12\times 9$ grid of bins. Let $y^{E}_{ib}$, $y^{R}_{ib}$ and $y^{O}_{ib}$
denote the numbers of tumor cells, responder cells and all remaining cells in bin $b$ of core $i$. The three counts are
disjoint, since a cell enters exactly one of them.

Tissue cores are round and often torn, so bins at the border contain less tissue. Let $A_{ib}$ denote the fraction of
bin $b$ that lies inside the convex hull of all cells of the core. We keep the bins with $A_{ib}\geq 1/2$ and use
$\log A_{ib}$ as an offset. We compute the hull from all cells without regard to their type. Note that a bin inside
the tissue with no cells of a given type is a true zero and stays in the likelihood. Removing such bins would select
on the outcome, because a bin is empty precisely when the densities we wish to model are low.

\subsection{First stage: the response to the tumor gradient}
\label{sec:response}
Whether a responder follows the tumor differently between groups is a question about the dependence of one latent
density surface on another. The first stage of
TERRAIN is the following model for the bins of core $i$:
\begin{align}
y^{E}_{ib} &\sim \mathrm{Poisson}\{A_{ib}\exp(\mu^{E}_i + x^{E}_{ib})\}, &
\mathbf{x}^{E}_i &= s^{E}_i\, \mathbf{f}_i, \nonumber\\
y^{O}_{ib} &\sim \mathrm{Poisson}\{A_{ib}\exp(\mu^{O}_i + x^{O}_{ib})\}, &
\mathbf{x}^{O}_i &= s^{O}_i\, \mathbf{g}_i, \label{eq:image}\\
y^{R}_{ib} &\sim \mathrm{Poisson}\{A_{ib}\exp(\mu^{R}_i + \eta_{ib})\}, &
\eta_{ib} &= \beta_i x^{E}_{ib} + \gamma_i\{(x^{E}_{ib})^2-(s^{E}_i)^2\} + \delta_i x^{O}_{ib} + s^{R}_i h_{ib}, \nonumber
\end{align}
where $\mathbf{f}_i$, $\mathbf{g}_i$ and $\mathbf{h}_i$ are independent Gaussian fields over the bins with mean zero, unit variance and the
common spatial correlation of Section~\ref{sec:spatial}. Poisson log-normal distributions are widely used for
multivariate counts \citep{AitchisonHo1989}, and model~\eqref{eq:image} is a binned form of the log Gaussian Cox
process \citep{Moller1998}.

The parameters of model~\eqref{eq:image} have the following interpretations:
\begin{itemize}
\item \emph{Steepness of the tumor gradient}, $s^{E}_i$. The standard deviation of the log tumor density across the core: large
for dense tumor nests beside nearly tumor-free stroma, small for tumor cells spread evenly.
\item \emph{Response}, $\beta_i$. The change in log responder density per unit change in log tumor
density, at a fixed density of the other cells; responder cells accumulate with the tumor cells when $\beta_i>0$ and are
depleted where tumor cells are dense when $\beta_i<0$.
\item \emph{Curvature}, $\gamma_i$. This allows the response to weaken or strengthen towards the tumor interior. The
fields have mean zero, so $\beta_i$ remains the average slope, and subtracting $(s^{E}_i)^2$ keeps $\mu^{R}_i$ as the
average log density.
\item \emph{Shared cellularity}, $\delta_i$. Some regions hold more cells of every type; the surface
$\mathbf{x}^{O}_i$ captures them, and $\delta_i$ measures how strongly the responder cells share in them.
\item \emph{Residual arrangement of the responder}, $s^{R}_i$. Variation in responder density that neither the tumor nor the other
cells explain.
\end{itemize}

\subsection{The tumor terrain: how it is estimated and used}
\label{sec:terrain}
\begin{figure}[t]
\centering
\includegraphics[width=\textwidth]{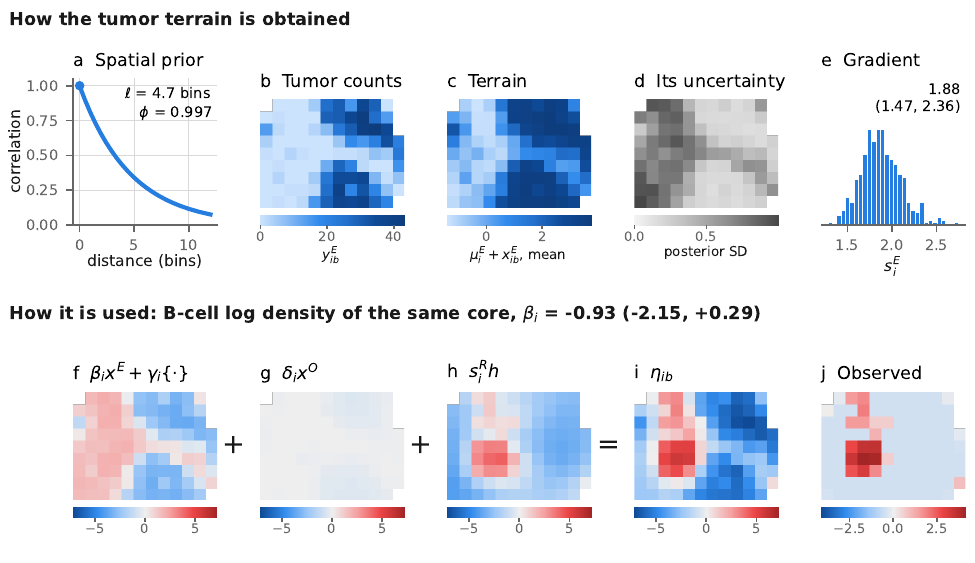}
\caption{The TERRAIN formulation on one colorectal core (diffuse inflammatory infiltration), with B cells as the
responder. Top: the spatial correlation~\eqref{eq:C} from the pilot (a), tumor counts per bin (b), posterior mean (c) and
standard deviation (d) of the tumor terrain $\mu^{E}_i+x^{E}_{ib}$, and the posterior of $s^{E}_i$ (e). Bottom: posterior
means of the terms of $\eta_{ib}$ in model~\eqref{eq:image} (f to h), their sum (i), and the centered observed log density
of B cells (j).}
\label{fig:model}
\end{figure}

We call the latent surface $\mu^{E}_i+\mathbf{x}^{E}_i$, the log density of tumor cells over core $i$, the \emph{tumor terrain}.
Figure~\ref{fig:model} shows how TERRAIN estimates and uses it on one colorectal core. The terrain is not obtained by
smoothing the counts before the analysis; it is a parameter of model~\eqref{eq:image}. The tumor counts (panel b) enter
through the Poisson likelihood with the tissue offset, and the field $\mathbf{f}_i$, with the correlation of
Section~\ref{sec:spatial} (panel a), lets neighboring bins borrow strength. The posterior then gives the whole surface
together with its uncertainty (panels c and d), which is largest where tumor cells are few. The posterior of $s^{E}_i$
summarizes how steep the terrain is (panel e).

The terrain then serves as the covariate for the responder. Its log density $\eta_{ib}$ is the sum of a part that
follows the terrain, a part shared with the other cells and a residual arrangement (panels f to i). Because the terrain
and $\beta_i$ are estimated jointly, the uncertainty of the terrain propagates to $\beta_i$, and the slope is not
attenuated by counting noise as a regression on the observed counts would be (challenge 2). In the core shown, B cells
are depleted over the tumor nests (panel f) and gather in one patch that the tumor does not explain (panel h).

\subsection{Why the response is separated from the gradient}
\label{sec:whynot}
A correlation between two densities mixes the response with the gradient. When $\gamma_i=0$, the correlation between the log densities of tumor cells and
responder cells implied by model~\eqref{eq:image} is
\begin{equation}
\mathrm{cor}(x^{E}_{ib},\eta_{ib}) =
\frac{\beta_i s^{E}_i}{\{(\beta_i s^{E}_i)^2+(\delta_i s^{O}_i)^2+(s^{R}_i)^2\}^{1/2}}.
\label{eq:corr}
\end{equation}
For a fixed response $\beta_i$, its magnitude increases with the steepness $s^{E}_i$. Consider $\beta_i=-0.5$,
$\delta_i=1$, $s^{O}_i=0.3$ and $s^{R}_i=0.2$. Then the correlation is $-0.81$ when $s^{E}_i=1$ and $-0.91$ when
$s^{E}_i=1.6$, although the responder cells respond to tumor density in the same way. TERRAIN assigns the two sources to separate parameters.

\subsection{Spatial correlation within a core}
\label{sec:spatial}
Neighboring bins share the same local tissue and tend to have similar densities. Let $d_{bb'}$ denote the distance
between the centers of bins $b$ and $b'$, in units of one bin. All fields have the correlation
\begin{equation}
C_{bb'} = \phi\exp(-d_{bb'}/\ell) + (1-\phi)\,\mathbf{1}(b=b').
\label{eq:C}
\end{equation}
The range $\ell$ controls how quickly the similarity decays with distance, and $\phi$ is the share of the variance that
is spatially structured. A single core carries little information on $(\ell,\phi)$. We therefore estimate them once per
cohort from 24 randomly chosen cores, with the priors $\ell\sim\mathrm{InvGamma}(5,15)$ and
$\phi\sim\mathrm{Beta}(2,2)$, and fix them at their posterior medians. This step does not use the group labels. Note
that fixing $(\ell,\phi)$ ignores their uncertainty, so we repeat the analysis at their 5\% and 95\% posterior
quantiles.

\subsection{Prior distributions}
\label{sec:priors}
\paragraph{Intercepts.} Each intercept has a normal prior with standard deviation 2, centered at the log of the average
count per unit of tissue, so the overall number of cells is learned from the core itself.

\paragraph{Role of the priors on the field standard deviations.} We use
$\log s\sim\mathrm{N}(-0.3,0.8^2)$ for every field standard deviation. This prior has median $0.74$ and central 95\%
interval $(0.15, 3.6)$, which covers nearly even arrangements as well as cores in which the density changes by
orders of magnitude.

\paragraph{Role of the priors on the associations.} We use $\beta_i,\delta_i\sim\mathrm{N}(0,1.5^2)$,
and
$\gamma_i\sim\mathrm{N}(0,0.5^2)$. A slope of one means that a doubling
of tumor density comes with a doubling of responder density, so the prior on $\beta_i$ allows responses well beyond
proportionality. The prior on $\gamma_i$ is tighter since curvature is identified mainly by the bins with extreme tumor
density. These values are our choices, and we examine their influence by doubling every prior standard deviation.

\subsection{Second stage: comparison of patient groups}
\label{sec:patients}
The second stage addresses challenges (3) and (4). Let $\theta_{i}$ denote either $\beta_i$ or $\log s^{E}_i$ for core $i$ of patient $p(i)$. We consider
\begin{equation}
\hat\theta_i \mid \theta_i \sim \mathrm{N}(\theta_i, v_i), \qquad
\theta_i = \alpha + \tau\, G_{p(i)} + u_{p(i)} + e_i, \qquad
u_p\sim\mathrm{N}(0,\sigma_u^2), \quad e_i\sim\mathrm{N}(0,\sigma_e^2),
\label{eq:stage2}
\end{equation}
where $G_p\in\{-1/2,1/2\}$ is the group of patient $p$. Our quantity of interest is the contrast $\tau$, the difference between groups. The variance $\sigma_u^2$ describes differences between patients and $\sigma_e^2$ describes
differences between cores of one patient. This is the structure of a random-effects meta-analysis \citep{Smith1995}, in
which each core plays the role of a study.

The inputs $\hat\theta_i$ and $v_i$ must not contain the first-stage prior, since it would otherwise enter once per
core. Let $m_i$ and $w_i$ denote the posterior mean and variance of $\theta_i$ from the first stage, and $m_0$ and $w_0$
the prior mean and variance. We divide the prior out under a normal approximation:
\begin{equation}
v_i = (w_i^{-1}-w_0^{-1})^{-1}, \qquad \hat\theta_i = v_i\,(m_i/w_i - m_0/w_0).
\label{eq:divide}
\end{equation}

In the liver cancer cohort each patient has a single core, so $\sigma_e$ is the combined standard deviation, and we
replace $u_p$ by a random effect of the tissue microarray block to absorb differences between blocks. The priors are
$\alpha\sim\mathrm{N}(0,1)$ and $\tau\sim\mathrm{N}(0,0.5^2)$, with $\mathrm{N}(0,0.5^2)$ truncated to positive values
for $\sigma_u$ and $\sigma_e$. This prior on $\tau$ places 95\% of its mass on differences in slope between $-1$ and $1$,
or equivalently on ratios of standard deviations between $0.4$ and $2.7$.

\subsection{How much a core has learned}
\label{sec:learned}
Instead of admitting cores by their number of cells, we measure what each core contributes by
\begin{equation}
R_i = 1 - w_i/w_0,
\label{eq:learned}
\end{equation}
the proportional reduction in variance from prior to posterior. The value $R_i=0$ indicates a core that says nothing
about $\theta_i$, and $R_i=1$ indicates a core for which the prior is irrelevant. Cores with $R_i<0.02$ have no usable
likelihood in~\eqref{eq:divide}, and neither have cores with $v_i\ge 100$, which for $\beta_i$ are those with $R_i$
below about $0.022$; such cores are not passed to the second stage. All other cores enter with the variance $v_i$,
so a core with few cells is weighted down rather than removed.

\subsection{Posterior computation}
\label{sec:computation}
We sample from the posterior distribution of each core with Hamiltonian Monte Carlo in Stan \citep{Carpenter2017}. Since the usual
parameterization of $\mathbf{f}_i$ mixes poorly when a core has many tumor cells, we sample the log densities of the tumor cells and of the other
cells in the coordinates of a Laplace approximation computed beforehand. The map is linear with fixed coefficients, so the posterior distribution is unchanged.

We run one chain per core with 400 warm-up and 400 retained iterations. A core is refitted with twice the number of
iterations, up to two times, if the split potential scale reduction factor, computed without rank normalization, exceeds
1.05 for any reported parameter or if more than 1\% of the transitions diverge. This rule does not refer to the estimates. Cores
that remain unconverged are excluded and counted. Given $(\ell,\phi)$, the cores are independent and we fit them in
parallel.

We fit model~\eqref{eq:stage2} with the R package \texttt{brms} \citep{Burkner2017}, using four chains of 3,000
iterations with the first 1,000 discarded. We check convergence with the rank-normalized
version of the same factor \citep{Vehtari2021}. We report the posterior mean of $\tau$, its 95\% credible interval, and the
two-sided posterior tail probability $p=2\min\{\Pr(\tau>0\mid\text{data}),\Pr(\tau<0\mid\text{data})\}$, which is below
$0.05$ exactly when the 95\% equal-tailed credible interval excludes zero. Finally, we assess the fit of model~\eqref{eq:image} through posterior
predictive checks \citep{Gabry2019}. For each core we compare the observed counts with replicated counts in three
respects that the likelihood does not target directly: the share of empty bins, the variance-to-mean ratio of each cell
type, and the correlation between the log counts of the two focal types.

\section{Simulation study}
\label{sec:simulation}

\subsection{Aims and generation of the tissue images}
We ask, under a rule fixed in advance, whether TERRAIN reports no difference in response when two groups differ only
in their tumor gradients, and whether it recovers a true difference. We do not simulate from model~\eqref{eq:image}. Each
image is built on a lattice of $27\times 36$ squares, $3\times 3$ per bin. Let $F$, $B$ and $Z_1, Z_2$ denote
independent smooth Gaussian surfaces on the lattice, each obtained by smoothing white noise with a Gaussian kernel of
four lattice squares and scaling to unit variance. For an image with gradient $\kappa$ and response $\beta$, the log
intensity of each cell type on lattice square $l$ is
\begin{align*}
\text{tumor cells:}\quad & c_E + \kappa F_l + 0.3B_l, &
\text{responder cells:}\quad & c_R + \beta\kappa F_l + 0.3B_l,\\
\text{T cells:}\quad & c_k + 0.3B_l + 0.3Z_{k,l}, &
\text{other cells:}\quad & c_O + 0.3B_l,
\end{align*}
where the constants $c$ set the numbers of cells ($c_E$ includes $-\kappa^2/4$, which limits the change in the number
of tumor cells with $\kappa$), $B$ acts as cellularity, and counts on each square are Poisson. The
surfaces are smoother than correlation~\eqref{eq:C}, the counts are aggregated from a finer scale, and the other cells
are the sum of four types. Each image has a gradient $\kappa = \kappa_g\exp(a_p + b_i)$ and a response
$\beta = \beta_g + c_p + d_i$, where $g$ is the group, $a_p, c_p\sim\mathrm{N}(0,0.15^2)$ vary between patients and
$b_i, d_i\sim\mathrm{N}(0,0.15^2)$ between cores of a patient. The groups differ in gradient, $\kappa_0 = 1.0$ and
$\kappa_1=1.6$, and the second has 20\% more cells.

\subsection{Scenarios}
We cross two settings with two study designs. In the \emph{null} setting the responses are equal ($\beta_g=-0.5$ in both
groups); in the \emph{effect} setting they differ ($\beta_0=-0.25$, $\beta_1=-0.75$). The \emph{multiple-core} design
mimics the colorectal cohort, with 35 patients contributing four cores each; the \emph{single-core} design mimics the
liver cohort, with 120 patients contributing one core each (98 and 22 per group). We label the scenarios G0 (null,
multiple cores), G0s (null, single core), R1 (effect, multiple cores) and R1s (effect, single core); each has 50
datasets. Since TERRAIN works on bins, the true contrasts are computed from 1,500 noise-free binned images per group:
$-0.002$ in G0 and G0s and $-0.499$ in R1 and R1s.

\subsection{Methods compared}
\label{sec:comparators}
TERRAIN is fitted with the first stage of Section~\ref{sec:computation}; its second stage uses two chains of 2,000
iterations with the first 1,000 discarded, and without a patient effect in the single-core designs. On the same 200 datasets we compare it with one method from each class of
the introduction and with a correlation analysis. The \emph{correlation analysis} compares, by a Welch $t$-test, each
patient's slope of the partial correlation between tumor and responder densities across quartiles of tumor density (ridge
penalty 0.15); its weakness is challenge (1). The \emph{Poisson mixed model} \citep{Bates2015} regresses the responder
count per bin on the observed log tumor density, its interaction with group and the observed log density of the other
cells, with an area offset and random intercepts for patient, image and bin (\texttt{lme4::glmer}), and tests the
interaction by a Wald test; its weakness is challenge (2). \emph{spicyR} \citep{Canete2022} compares the L-function
between tumor and responder cells by its weighted mixed model with a patient effect (version 1.22.0, defaults), and
\emph{SpaceANOVA} \citep{Seal2024} compares the pair correlation function on radii 0 to 150 by a functional analysis of
variance, univariate and, with several cores per patient, multilevel (version 0.1.0, documented settings); the
weakness of both is the reference of complete spatial randomness.

\subsection{Performance measures and the rule for passing}
The methods estimate different quantities, so we compare decisions. For each method, scenario and significance level
$\alpha$ between 0 and 0.2, we record the share of the 50 datasets with $p<\alpha$; for TERRAIN, $p$ is the two-sided
posterior tail probability of Section~\ref{sec:computation}. Under equal responses a method that targets the response
should report a difference in a share close to $\alpha$; under unequal responses the share is the power. For TERRAIN we
also record whether the 95\% interval of the contrast covers the true value, and a call of direction, a posterior
probability above 0.975 that the contrast is positive or negative. We decided in advance that TERRAIN passes if
(i) in G0 and G0s, the interval covers zero in at least 44 of 50 datasets, at most 6 give a call of direction, and the
mean estimate lies within $0.05$ of zero; (ii) in R1 and R1s, the interval covers the true contrast in at least 44 of 50
datasets; and (iii) the potential scale reduction factor of the second stage is at most 1.01 in at least 95\% of fits.
A failed fit counts as a failure; the Monte Carlo standard error of a coverage near 95\% is about 3 percentage points.

\subsection{Results}
\label{sec:simresults}

\begin{figure}[t]
\centering
\includegraphics[width=\textwidth]{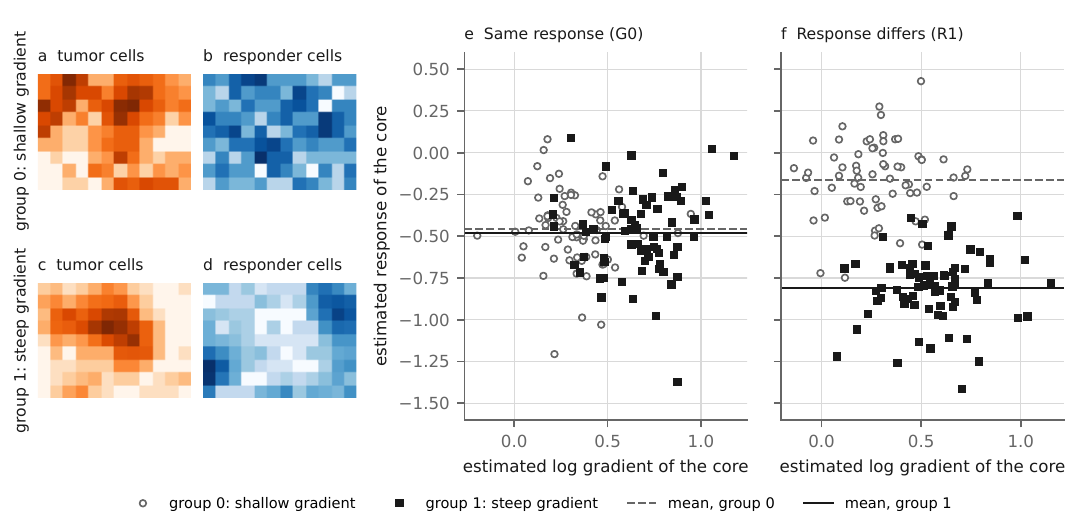}
\caption{One simulated dataset seen by TERRAIN. (a--d) One core from each group of a G0 dataset (the core whose true
gradient is closest to its group median): counts of tumor (a, c) and responder cells (b, d) per bin, on a log scale. Both
groups have response $-0.5$. (e) Every core of the dataset placed by its Stage~1 estimates of the log gradient and the
response; lines are group means. (f) The same for an R1 dataset, with true responses $-0.25$ and $-0.75$.}
\label{fig:simdesign}
\end{figure}

\paragraph{What TERRAIN sees in a simulated dataset.} Figure~\ref{fig:simdesign} opens one dataset of G0. In the core
from the group with the shallow gradient, tumor cells are spread across most bins (panel a); in the core from the group
with the steep gradient, they are packed into one region (panel c). In both, the responder cells are fewest where the
tumor cells are most numerous (panels b and d). Figure~\ref{fig:simdesign}e places every core by its two Stage~1
estimates: the groups separate along the gradient but not along the response. Across the 50 datasets of G0, the mean
estimated log gradients were $0.30$ and $0.64$ and the mean responses $-0.44$ and $-0.48$, and within a group the
response of a core did not follow its gradient (median correlation $0.08$). In R1 (Figure~\ref{fig:simdesign}f) the
groups separate along both axes, with mean responses of $-0.21$ and $-0.73$ against true values of $-0.25$ and $-0.75$.
In other words, the first stage assigns a change in the steepness of the tumor to the gradient and a change in how the
responder follows the tumor to the response, the separation that challenge (1) requires.

\begin{figure}[t]
\centering
\includegraphics[width=\textwidth]{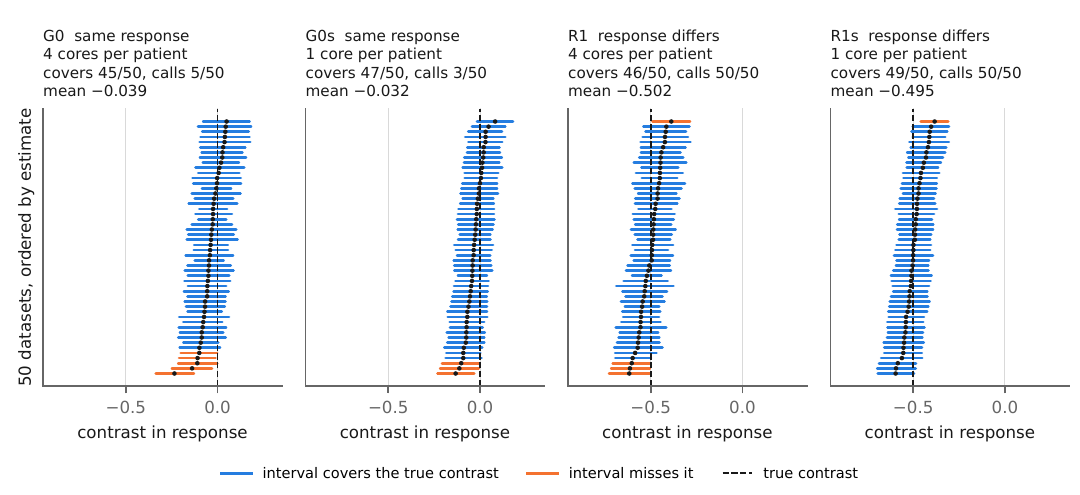}
\caption{TERRAIN's 95\% credible interval of the contrast in response in the 50 datasets of each scenario, ordered by the
posterior mean (dots); blue intervals cover the true contrast (dashed) and orange ones miss it. Panel titles give the
intervals covering the truth, the calls of direction and the mean of the posterior means.}
\label{fig:simestimates}
\end{figure}

\paragraph{Calibration and coverage.} Figure~\ref{fig:simestimates} shows the 95\% credible interval of the contrast in
every dataset. Under equal responses the intervals are centered close to zero: 45 of 50 covered zero in G0 and 47 in G0s,
with 5 and 3 calls of direction. The mean estimates, $-0.039$ and $-0.032$, show a small shift to the left of the dashed
line, and every interval that missed zero lay below it. When the responses differed, 46 and 49 of 50 intervals covered
the true contrast in R1 and R1s, the mean estimates were $-0.502$ and $-0.495$, and every interval excluded zero. The
intervals were narrower in the single-core designs (mean width $0.19$ against $0.23$), which have 120 patients against 35.
TERRAIN therefore met every condition of the rule, and all but two of the 400 second-stage fits had a potential scale
reduction factor of at most $1.01$.

\begin{figure}[t]
\centering
\includegraphics[width=\textwidth]{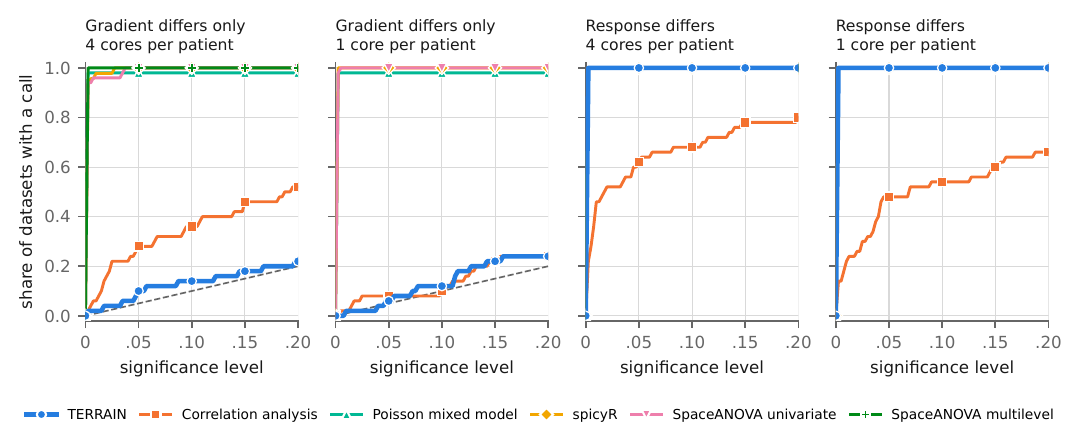}
\caption{Share of the 50 simulated datasets in which each method reports a group difference in response ($p<\alpha$),
against $\alpha$. Left: only the gradient differs, so a calibrated method follows the diagonal. Right: the responses
differ by $-0.5$, so the share is the power; the three published methods lie at 1, hidden by the line of TERRAIN.
SpaceANOVA multilevel needs several cores per patient. spicyR exceeded the memory of our computer on some of the largest
datasets and completed 46, 49, 41 and 48 of the 50 datasets of the four scenarios.}
\label{fig:comparators}
\end{figure}

\paragraph{Comparison with the other methods.} Figure~\ref{fig:comparators} plots, for each method, the share of datasets
with a reported difference against the significance level. Under equal responses the curve of TERRAIN stays close to the
diagonal, as a calibrated test should, with 5 of 50 datasets of G0 and 3 of G0s at $\alpha=0.05$. The correlation
analysis lies above the diagonal in G0 (14 of 50) and close to it in G0s (4). The curves of the three published methods
rise to one at the smallest levels: the Poisson mixed model reported a difference in 49 of 50 datasets of both G0 and G0s,
SpaceANOVA in all 50 of each, and spicyR in every dataset it completed (46 of 46 and 49 of 49). When the responses
differed, TERRAIN detected the difference in all 50 datasets of R1 and R1s, the correlation analysis in 31 and 24, and
the published methods in every dataset. The Poisson mixed model behaves as challenge (2) predicts: its slope on the
observed tumor density is attenuated by the noise of the counts, more so in the group with the shallower gradient. spicyR
and SpaceANOVA detect a real change in co-occurrence, caused by the change in tumor clustering, and attribute it to the
responder. In summary, TERRAIN was the only method that kept close to the nominal rate when the responses were equal and
detected the difference when they were not; the power of the published methods carries no information about the
response, because they report a difference whether or not one exists.

\paragraph{Computation.} Of the 26,000 cores fitted, 803 needed a second run, 17 a third, and 3 remained unconverged;
the median core took 10 seconds on one processor thread.

\section{Application to colorectal and liver cancer}
\label{sec:data}

\subsection{Cohorts and analysis plan}
\label{sec:cohorts}
\paragraph{Colorectal cancer.} The first cohort consists of tissue microarray cores of colorectal cancer imaged by CODEX
\citep{Schurch2020}: 258,385 cells in 140 cores from 35 patients, four cores per patient, each cell carrying one of 16
types. Seventeen patients show a Crohn's-like reaction (CLR) and 18 diffuse inflammatory infiltration (DII). Besides the
tumor cells, 13 cell types serve in turn as the responder; memory and other CD4$^{+}$ T cells are pooled, and
macrophages are the CD68$^{+}$ and CD163$^{+}$ cells.

\paragraph{Hepatocellular carcinoma.} The second cohort consists of 288 CODEX cores from 287 patients with hepatocellular
carcinoma on 10 tissue microarray blocks \citep{Qiu2024}; for the one patient with two cores we keep the larger. Nine
major cell types serve in turn as the responder, with the vimentin-positive macrophages that \citet{Qiu2024} describe
as immune-suppressive. Vascular tumor emboli were present in 54 of the 287 patients.

\paragraph{Analysis plan.} We fit TERRAIN with the settings of Section~\ref{sec:computation}; the label-blind pilot is
run once per cohort and used for every responder, and the cells of all other types form the third count. The contrast
is DII minus CLR in the colorectal and emboli minus no emboli in the liver cohort. The response is the quantity of
interest, so we compare $\beta$ only. In total, 23 responders were examined, 13 in the colorectal and 10 in the liver
cohort.

\subsection{Results}
\label{sec:dataresults}
\paragraph{Fitting.} The pilot placed the spatial range at 4.7 bins (90\% interval 3.9 to 5.5) in the colorectal and
3.2 bins (2.8 to 3.7) in the liver cohort, with structured shares above 0.99. Across responders, 5 to 15 of the 140
colorectal cores did not converge, mostly cores with few tumor cells, and all 287 liver cores converged. Posterior
predictive checks found no systematic misfit for the dispersion of the counts or the correlation between log counts:
the observed value lay in the outer 5\% of replicates in at most 4\% of cores. Empty bins, however, were more frequent
than predicted in 13\% to 31\% of the cores, depending on the cohort and cell type; they typically lie in gaps of the tissue inside its convex hull.

\paragraph{Responses across cell types.} Table~\ref{tab:responders} gives the contrast for every responder. In most cell
types the response was similar in the two groups, and the 95\% credible intervals excluded a difference of $0.5$, the
size used in the simulation, for 10 of the 13 colorectal and 8 of the 10 liver responders. Two responses differed
between the groups.

\begin{table}[t]
\centering
\small
\caption{Contrast in the response to tumor density between groups of patients, for every responder, ordered by $p$ within
each cohort. CrI, credible interval; $p$, two-sided posterior tail probability. Cores are those entering the second
stage.}
\label{tab:responders}
\setlength{\tabcolsep}{4pt}
\begin{tabular}{llrcrr}
\toprule
Cohort & Responder & Contrast & 95\% CrI & $p$ & Cores \\
\midrule
Colorectal (DII $-$ CLR) & B cells & $-0.40$ & $(-0.72, -0.09)$ & 0.015 & 128 \\
 & Adipocytes & $-0.28$ & $(-0.71, +0.16)$ & 0.20 & 123 \\
 & Regulatory T cells & $+0.16$ & $(-0.11, +0.43)$ & 0.22 & 127 \\
 & Vasculature & $-0.13$ & $(-0.37, +0.12)$ & 0.29 & 126 \\
 & Smooth muscle & $-0.11$ & $(-0.33, +0.10)$ & 0.31 & 131 \\
 & Macrophages & $+0.07$ & $(-0.08, +0.22)$ & 0.34 & 131 \\
 & CD4$^{+}$ T cells & $-0.09$ & $(-0.29, +0.12)$ & 0.41 & 122 \\
 & Stroma & $+0.05$ & $(-0.09, +0.20)$ & 0.50 & 135 \\
 & Plasma cells & $-0.07$ & $(-0.36, +0.21)$ & 0.62 & 130 \\
 & NK cells & $-0.13$ & $(-0.66, +0.42)$ & 0.64 & 123 \\
 & CD8$^{+}$ T cells & $-0.04$ & $(-0.24, +0.16)$ & 0.73 & 129 \\
 & Granulocytes & $-0.03$ & $(-0.22, +0.16)$ & 0.76 & 126 \\
 & Other immune cells & $-0.04$ & $(-0.32, +0.22)$ & 0.78 & 131 \\
\midrule
Liver (emboli $-$ none) & Biliary cells & $-0.53$ & $(-1.02, -0.06)$ & 0.030 & 241 \\
 & Regulatory T cells & $-0.13$ & $(-0.35, +0.08)$ & 0.23 & 271 \\
 & Lymphatic endothelium & $-0.19$ & $(-0.58, +0.19)$ & 0.33 & 258 \\
 & CD8$^{+}$ T cells & $-0.08$ & $(-0.25, +0.09)$ & 0.36 & 287 \\
 & Macrophages & $+0.09$ & $(-0.14, +0.32)$ & 0.45 & 285 \\
 & Endothelial cells & $+0.07$ & $(-0.16, +0.30)$ & 0.55 & 283 \\
 & Vimentin$^{+}$ macrophages & $+0.05$ & $(-0.23, +0.34)$ & 0.72 & 269 \\
 & Fibroblasts & $-0.05$ & $(-0.39, +0.29)$ & 0.78 & 286 \\
 & B cells & $+0.03$ & $(-0.30, +0.34)$ & 0.86 & 273 \\
 & CD4$^{+}$ T cells & $+0.00$ & $(-0.17, +0.18)$ & 1.00 & 287 \\
\bottomrule
\end{tabular}

\end{table}

\subsection{Biological findings and implications}
\label{sec:findings}
\begin{figure}[t]
\centering
\includegraphics[width=\textwidth]{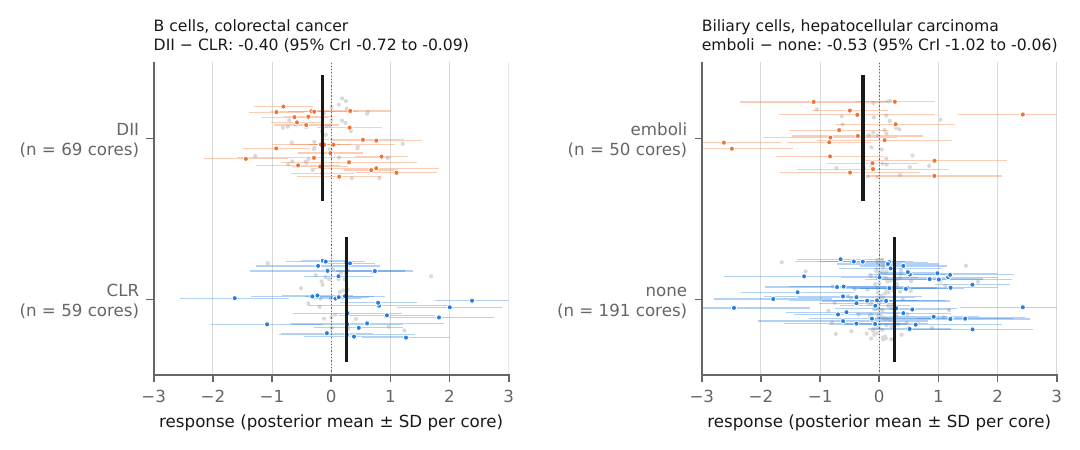}
\caption{Response to tumor density in each core for the two responders that differed between groups: B cells in
colorectal cancer (left) and biliary cells in hepatocellular carcinoma (right). Each point is one core entering the
second stage, with its posterior mean and standard deviation; cores with fewer than 20 responder cells are grey, without
bars. Vertical bars are the posterior group means. CLR, Crohn's-like reaction; DII, diffuse inflammatory infiltration.}
\label{fig:findings}
\end{figure}

\paragraph{Finding 1: B cells in colorectal cancer.} In tumors with a Crohn's-like reaction, B cells were denser where
tumor cells were denser, with a group mean response of $0.26$; in tumors with diffuse inflammatory infiltration they were
less dense there, with a group mean of $-0.14$. The contrast DII minus CLR was $-0.40$ (95\% credible interval $-0.72$
to $-0.09$, $p=0.015$; Figure~\ref{fig:findings}, left). B cells are a main component of the lymphoid aggregates that
define the Crohn's-like reaction \citep{Graham1990,Gulubova2024}, described beyond the advancing tumor edge
\citep{Graham1990}. Our finding adds a within-core view: in cores of these tumors, sampled at the invasive front
\citep{Schurch2020}, B cells co-localized with the tumor-dense areas. We are not aware of a report of this pattern, and
it calls for confirmation in an independent cohort.

\paragraph{Finding 2: biliary cells in hepatocellular carcinoma.} In tumors without vascular emboli, biliary cells were
denser where tumor cells were denser, with a group mean response of $0.26$; in tumors with emboli they were less dense
there, with a group mean of $-0.28$. The contrast was $-0.53$ ($-1.02$ to $-0.06$, $p=0.030$; Figure~\ref{fig:findings},
right). This is consistent with the ductular reaction, a proliferation of biliary-type ductules that surrounds
non-invasive hepatocellular nodules but is absent at the invasive front \citep{Park2007}, and is more extensive in the
tissue around tumors with severe microscopic vascular invasion \citep{Xu2014}. In other words, biliary cells move to
the tumor-poor parts of the core as the tumor becomes invasive; the finding corroborates existing knowledge at the level
of single cells within a core.

\paragraph{Clinical characteristics.} We regressed each patient's response on clinical characteristics by weighted
linear regression, with weights $1/(v_i+\hat\sigma_e^2)$, where $\hat\sigma_e$ is the between-core standard deviation of
the second stage; in the colorectal cohort the four cores of a patient were first combined with the same weights. The B-cell response was lower in patients with vascular invasion ($-0.43$, 95\% confidence interval $-0.78$ to $-0.08$,
$p=0.018$). In the liver cohort, after adjustment for emboli, the biliary response tended to be lower in patients with
higher serum alpha-fetoprotein, although the interval included zero ($-0.20$ per standard deviation of log
alpha-fetoprotein, 95\% confidence interval $-0.41$ to $0.01$, $p=0.059$).

\paragraph{Robustness against the construction.} Two features of the construction could produce a finding of this kind.
First, B cells and biliary cells are sparse: the median core held 14 B cells, and 155 of the 287 liver cores held no
biliary cells. Restricting the second stage to cores with at least 20 responder cells left 56 colorectal and 69 liver
cores, and the contrasts grew rather than shrank: $-0.46$ ($-0.91$ to $0.00$, $p=0.052$) for B cells and $-0.64$
($-1.25$ to $-0.01$, $p=0.048$) for biliary cells, with wider intervals from fewer cores. Second, the fixed spatial scale
and the first-stage priors are our choices. Across the four sensitivity versions, the contrast for B cells ranged from
$-0.45$ to $-0.38$ and every interval excluded zero ($p$ from $0.006$ to $0.026$). The contrast for biliary cells ranged
from $-0.56$ to $-0.53$; its interval excluded zero in three versions ($p$ from $0.019$ to $0.034$) and reached $0.02$
when the prior standard deviations were doubled ($p=0.057$). The size of both contrasts is therefore stable, and the
evidence for the biliary contrast is the more sensitive to the prior.

\paragraph{Implications and limitations of the data.} The two findings concern rare cell types and modest numbers of
patients, 35 in the colorectal and 54 with emboli in the liver cohort, without an independent replicate. They are
candidates for confirmation rather than established biology.

\section{Discussion}
\label{sec:discussion}

We have proposed TERRAIN, a two-stage Bayesian model that separates how a cell population responds to tumor density
from how steeply the tumor density varies within a tissue core. Where a correlation depends on both
(equation~\eqref{eq:corr}), TERRAIN regresses one latent density on the other and weights each core by what it has
revealed. In simulation it kept its false reports near the nominal rate when only the gradient differed, where the
correlation analysis and three published methods did not, and it detected every true difference. Applied to every
annotated cell type of two cohorts, it found that B cells co-localize with tumor-dense areas in colorectal cancers with
a Crohn's-like reaction but not with diffuse inflammatory infiltration, and that biliary cells move away from
tumor-dense areas in hepatocellular carcinomas with vascular emboli, in line with the loss of the ductular reaction at
the invasive front \citep{Park2007}. Both concern sparse cell types and grew stronger when cores with few responder cells
were set aside; the other 21 responders did not differ.

\paragraph{Limitations.} First, the exponential correlation is rougher than smooth tissue surfaces, so part of the
variation of the tumor surface is attributed to noise and the gradient is underestimated by an amount that depends on
the number of cells; choosing a smoother family, such as the Mat\'ern, in the label-blind pilot is our first extension.
Second, the spatial range and the structured share of variance are fixed at their pilot values; our sensitivity analyses
vary them, but a joint treatment would propagate their uncertainty. Third, bins with no cells inside the tissue were
more frequent than the model predicts in 13\% to 31\% of the cores, which a finer mask of the tissue would remove.
Fourth, the second stage approximates each core's likelihood by a normal distribution; a version that uses the
posterior draws directly \citep{Lunn2013}, included in the supplementary code, avoids it for cores with skewed
likelihoods. Fifth, one core per patient
in the liver cohort cannot separate variation between patients from variation within a tumor. Finally, TERRAIN needs at
least one further population besides the tumor and the responder; cores made almost entirely of two cell types call for
a symmetric model.

\paragraph{Extensions.} The model extends directly to several responders fitted jointly, by adding one regression on the
tumor surface for each, and to continuous patient characteristics in the second stage. Since the cores are fitted
independently, the computing time grows linearly with the number of cores; the 287 liver cores took about two minutes on 14
processor threads.

\section*{Disclosure statement}
\ifdefined\named A.R. has relationships with Voxel Analytics LLC, Genophyll, Tempus, Telperian, Tata Consultancy
Services, Fred Hutchinson Cancer Center, and the Indian Institute of Science. S.B. and T.L.F. declare no competing
interests.\else Disclosures are withheld for anonymous review.\fi

\section*{Statement on the use of generative AI}
A generative AI assistant (Claude, Anthropic) was used to polish the writing of the manuscript and to recheck the code.
\ifdefined\named The idea and the development of the code are S.B.'s own.\else The idea and the development of the code are
the authors' own.\fi

\section*{Data and code availability}
The colorectal cancer CODEX cell table and patient annotation are available from The Cancer Imaging Archive
(\url{https://doi.org/10.7937/TCIA.2020.FQN0-0326}). The hepatocellular carcinoma CODEX cell table and clinical annotation
were released by \citet{Qiu2024} on Mendeley Data (\url{https://data.mendeley.com/datasets/km2df7y256}).
TERRAIN is implemented in the Python package \texttt{terrain}, with the Stan programs of both stages, the simulator of
Section~\ref{sec:simulation}, tests that reproduce the first-stage estimates reported here, and documentation.
\ifdefined\named
The package is in the GitHub repository \url{https://github.com/sagnikbhadury/TERRAIN}, private during review, available
from the corresponding author on request, and public at publication, when the analysis scripts and run logs will be
archived with it as a versioned release with a DOI.
\else
The repository link is withheld for anonymous review; the package is included, anonymized, in the supplementary code
archive and will be made public at publication.
\fi

\bigskip
\begin{center}{\large\bf SUPPLEMENTARY MATERIAL}\end{center}
\begin{description}
\item[Code:] the Python package \texttt{terrain} and the scripts of the analyses, the simulation study and the
figures, with run logs (zip archive). \ifdefined\named\else The archive is anonymized for review.\fi
\item[Simulation results:] the per-core first-stage estimates and the per-dataset results of every method for the 200
simulated datasets of Section~\ref{sec:simulation}, with the true contrasts (zip archive of CSV files); the package
regenerates every dataset cell for cell.
\end{description}

\bibliographystyle{apalike}
\bibliography{references}
\end{document}